\documentclass[conference]{IEEEtran}
\IEEEoverridecommandlockouts
\usepackage{cite}
\usepackage{amsmath,amssymb,amsfonts}
\usepackage{graphicx}
\usepackage{textcomp}
\usepackage{xcolor}
\usepackage{booktabs}
\usepackage{balance}
\graphicspath{{figures/}}

\begin{document}

\title{Multimodal Keyword Spotting: The UZH-CL Submission to the MISP 2026 Challenge}
%with Foundation Model Front-Ends
\author{\IEEEauthorblockN{Lina Na$^{1}$, Aref Farhadipour$^{1}$, Teodora Vukovic$^{1}$, Srikanth Madikeri$^{1}$,\\ Petr Motlicek$^{2,3}$, Volker Dellwo$^{1}$}
\IEEEauthorblockA{$^{1}$Department of Computational Linguistics, University of Zurich, Switzerland \\ $^{2}$Idiap Research Institute, Switzerland \qquad
$^{3}$Brno University of Technology, Czech Republic\\
\texttt{\{lina.na, aref.farhadipour\}@uzh.ch}\\
}
}

\maketitle

\begin{abstract}
We present the UZH-CL system for the MISP 2026 Challenge on open-vocabulary, tri-modal (text, audio, and visual) query-by-example keyword spotting (QEKS). To overcome the fragility of audio-only systems in noisy environments, we replace the lightweight front-end of the official baseline with the audio and vision encoders of the Qwen3-Omni foundation model. Because the low token rate of Qwen3-Omni compresses temporal information, we introduce a learnable gated fusion module that integrates WavLM-Large features. The cross-modal matcher is optimized via a four-stage noise curriculum, culminating in a targeted out-of-vocabulary fine-tuning phase. Furthermore, we explore an alternative front-end adaptation using parameter-efficient Wavelet Prompt Tuning. Evaluated on the blind Challenge Eval set, our best single model achieves an Area Under the Curve (AUC) of 0.8994 and 0.9365 on the inset and outset conditions, respectively, securing first place on the official primary ranking and demonstrating the efficacy of large-scale multimodal foundation models for keyword spotting. To support future research, our code is publicly available.\footnote{\texttt{https://github.com/NeoCitran-oss/UZH-CL-MISP-QEKS}}
\end{abstract}


\section{Introduction}
Query-by-example keyword spotting (QEKS) detects arbitrary user-defined keywords by matching a query utterance against an enrolled spoken or textual example~\cite{lopez2022deep,chen2015query,kim2019query}. To improve robustness, this matching process can be formulated as a multimodal task integrating both audio and visual modalities. However, the audio modality remains fragile under the noise, reverberation, and overlapping speech of realistic environments. Recent open-vocabulary systems align audio and text embeddings~\cite{navon2024open,nishu2024flexible,li2025phoneme}, yet they ignore the speaker's lip motion, a cue that stays informative when the audio is unreliable and helps audio-visual recognition, person identification, and wake-word spotting~\cite{afouras2022deep,chen2022first,zhang2023vekws,farhadipour2026towards,farhadipour2024comparative}. The MISP 2026 Challenge closes this gap with MISP-QEKS~\cite{xiong2025mispqeks}, the first large-scale tri-modal QEKS benchmark. Given a text enrollment and an audio-visual query clip, a system predicts whether the query contains the enrolled keyword, evaluated by AUC and EER on an \emph{inset} (in-vocabulary, seen speakers) and an \emph{outset} (out-of-vocabulary, unseen speakers) condition of a blind final evaluation set.

\begin{figure*}[!t]
\centering
\includegraphics[width=0.9\textwidth, trim=0.5cm 1.75cm 1cm 1.5cm, clip]{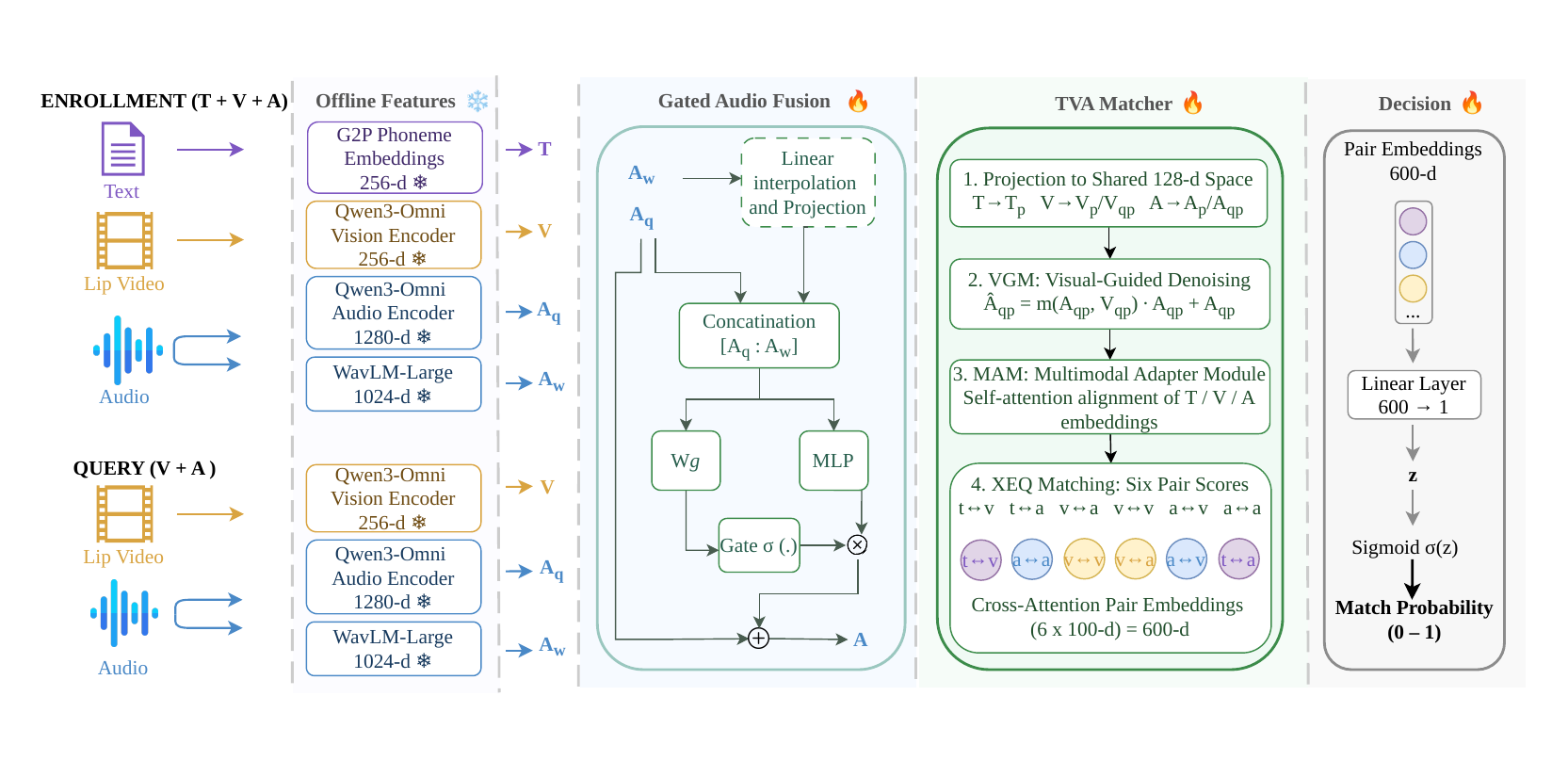}
\caption{End-to-end pipeline. Stage~1 extracts all features offline with frozen encoders, Stage~2 applies the gated dual-stream audio fusion, Stage~3 is the trainable TVA matcher, and Stage~4 produces the decision.}
\label{fig:pipeline}
\end{figure*}

The official baseline couples a cross-modal enrollment-query matcher (XEQ-Matcher) with a Visual Gating Module (VGM) for lip-guided denoising and a multimodal alignment module (MAM) for phone-level cross-modal consistency~\cite{xiong2025mispqeks}, but its Whisper-Tiny~\cite{radford2023robust} audio front-end struggles with noisy queries. While this matching backend is effective, the representation front-end leaves room for improvement. Therefore, we retain the matcher and its objective and concentrate on the representation front-end and the training schedule by introducing a new set of encoders. Specifically, we draw both perceptual streams from the Qwen3-Omni foundation model~\cite{xu2025qwen3omni}. To further mitigate the noise conditions affecting the audio modality, we fuse the audio stream with WavLM-Large~\cite{chen2022wavlm} through a learnable gate, and train the system with a staged noise curriculum and targeted fine-tuning. The resulting system placed first on the official primary ranking. We describe all submitted systems, including a parameter-efficient Wavelet Prompt Tuning (WPT)~\cite{farhadipour2026spoofing} for the audio and vision encoders of the Qwen3-Omni model, and report them on all data conditions.

%\section{Task and Data}
In the MISP-QEKS dataset, each sample is an enrollment-query pair with a binary label. Specifically, the enrollment side provides the target keyword in three modalities (text, audio, and lip video), whereas the query side provides only audio and lip video to be searched. To ensure the task remains challenging, approximately a quarter of the negative pairs are designed to be phonetically confusable with the enrolled keyword~\cite{xiong2025mispqeks}. MISP-QEKS is built from LRS2~\cite{afouras2022deep} word-level segments mixed with real recorded background noise at $\{5,0,-5,-10\}$~dB, totaling 193.6~h, 9{,}830 keywords, and 610k pairs~\cite{xiong2025mispqeks}. We use the \texttt{train} split (500k pairs, 8{,}357 keywords, 1:4 positive-to-negative) for training and the labeled evaluation splits \texttt{Eval-seen} and \texttt{Eval-unseen} (50k pairs each, in- and out-of-vocabulary) for controlled comparison. The final ranking is computed on a separate blind \emph{Challenge Eval} set (50k inset and 50k outset pairs, hidden labels and query transcriptions), scored on Codabench. The \textbf{blind} \emph{Challenge Eval} set was strictly excluded from all training phases, while the \textbf{labeled} \texttt{Eval-unseen} split was used as supplementary training data for our final submitted system (Stage~D in Table~\ref{tab:results}).

\section{Proposed System}
The overall architecture of our proposed system is illustrated in Fig.~\ref{fig:pipeline}, encompassing offline feature extraction, gated audio fusion, tri-modal (TVA) matching, and the final decision module. We deliberately retain the baseline matcher topology and its training objective; this ensures that all performance gains are directly attributable to our novel front-end representations, the audio fusion module, and the optimized training schedule.

\subsection{Unified Qwen3-Omni Front-End}
We isolate the audio and vision towers of Qwen3-Omni-30B-A3B-Instruct~\cite{xu2025qwen3omni} as frozen modules, extracting all features offline. The audio encoder (AuT) processes 128-bin log-mel spectrograms to produce 1280-d representations at 12.5~Hz (capped at 100 frames), taken just before the language-model projection. The vision encoder embeds lip-region frames into 256-d (capped at 50 frames). Text uses 256-d per-phoneme grapheme-to-phoneme decoder states (capped at 40 tokens). To augment the frozen audio features, we precompute noisy variants by mixing the official noise corpus at various SNRs offline. Training dynamically samples from clean or noisy banks (probability $P_{\mathrm{n}}$), while inference uses clean features.

\subsection{Gated Dual-Stream Audio Fusion}
The 12.5~Hz Qwen3-Omni token rate compresses temporal audio representation needed to discriminate short keywords. We therefore introduce WavLM-Large~\cite{chen2022wavlm} ($\sim$50~Hz, denoising pre-training) as a complementary stream. With Qwen3-Omni frames $\mathbf{A_w}\in\mathbb{R}^{T\times1280}$ and WavLM frames interpolated to length $T$ and projected to $\tilde{\mathbf{W_g}}$, we fuse $\mathbf{u}=[\mathbf{A_q};\tilde{\mathbf{A_w}}]$ via a gated residual connection: $\mathbf{A}=\mathbf{A_q}+\mathbf{g}\odot f(\mathbf{u})$, where $\mathbf{g}=\sigma(W_g\mathbf{u})$ is a sigmoid gate and $f$ is a two-layer MLP ($2560\!\rightarrow\!1280\!\rightarrow\!1280$). This residual form safely falls back to Qwen3-Omni when WavLM is uninformative. Only the projection, $f$, and $W_g$ are trained.

\subsection{TVA Matcher and Objective}
Following the baseline~\cite{xiong2025mispqeks}, text, video, and audio are projected into a shared 128-d space. The VGM uses cross-attention over the query lip sequence to predict a mask $\mathbf{m}$, residually denoising the audio ($\hat{\mathbf{s}}=\mathbf{s}\odot\mathbf{m}+\mathbf{s}$) with clean-feature supervision. The MAM enforces cross-modal consistency by cross-substituting time-aligned audio/video frames and pulling phone-pooled vectors toward text-phone embeddings via MSE loss. For pair scoring, each enrollment-query modality pair yields a cosine-similarity matrix, smoothed and summarized by a transformer and GRU into a 100-d embedding. While six heads score modality subsets during training, the primary \texttt{tva\_va} head concatenates all six into a 600-d vector, mapped to a logit $z$ via a linear classifier, yielding match probability $\hat{p}=\sigma(z)$. The training loss is
\begin{equation}
\mathcal{L}=\!\!\sum_{m\in\mathcal{M}}\!\!\mathcal{L}_{\mathrm{BCE}}^{(m)}
+0.1\!\sum_{c\in\mathcal{C}}\!\mathcal{L}_{\mathrm{con}}^{(c)}
+0.5\,\mathcal{L}_{\mathrm{align}}
+\lambda_{\mathrm{d}}\,\mathcal{L}_{\mathrm{denoise}},
\label{eq:loss}
\end{equation}
with $\mathcal{M}=\{\texttt{t\_a},\texttt{a\_a},\texttt{ta\_a},\texttt{ta\_va},\texttt{tva\_a},\texttt{tva\_va}\}$ the six BCE heads, $\mathcal{C}$ the six phone-level contrastive pair terms, $\mathcal{L}_{\mathrm{align}}$ the MAM MSE, and $\mathcal{L}_{\mathrm{denoise}}$ a KL divergence between softmax-normalized denoised and clean audio features ($\lambda_{\mathrm{d}}{=}0.01$; $0.03$ in Stage~D).

\begin{table*}[!t]
\caption{AUC/EER (\%) on dev, labeled eval, and blind Codabench. ``--'' denotes unavailable results. $^\dagger$Stage~D uses Eval-Unseen (labeled) for extra training, so Eval-Unseen(labeled) scores may be optimistic. Challenge-Eval (blind) is excluded from any training.}
\label{tab:results}
\centering
\footnotesize
\setlength{\tabcolsep}{5pt}
\begin{tabular}{@{}lcccccc@{}}
\toprule
& \multicolumn{2}{c}{\textbf{Dev}} & \multicolumn{2}{c}{\textbf{Eval (labeled)}} & \multicolumn{2}{c}{\textbf{Challenge Eval (blind)}} \\
\cmidrule(lr){2-3}\cmidrule(lr){4-5}\cmidrule(l){6-7}
\textbf{System} & \textbf{Seen} & \textbf{Unseen} & \textbf{Seen} & \textbf{Unseen} & \textbf{Seen} & \textbf{Unseen} \\
\midrule
Official baseline (XEQ+VGM+MAM)~\cite{xiong2025mispqeks} & -- & -- & 0.8594/21.60 & 0.8544/21.49 & -- & -- \\
\midrule
Stage A: single audio stream & 0.9631/10.12 & 0.9791/6.92 & 0.9541/11.57 & 0.9734/7.80 & 0.8377/24.11 & 0.8541/22.60 \\
WPT-adapted encoders & 0.9678/8.90 & 0.9812/6.37 & 0.9592/10.56 & 0.9767/7.14 & 0.8513/23.03 & 0.8598/22.15 \\
Stage B: dual-stream fusion & 0.9643/10.79 & 0.9806/6.39 & 0.9598/11.31 & 0.9790/7.12 & 0.8611/22.49 & 0.8756/21.26 \\
Stage C: full noise curriculum & 0.9649/11.47 & 0.9786/7.70 & 0.9597/11.73 & 0.9785/8.12 & 0.8753/22.19 & 0.8917/20.66 \\
Three-checkpoint fusion & 0.9693/10.10 & 0.9811/6.59 & 0.9651/10.68 & 0.9811/6.93 & 0.8770/21.76 & 0.8934/20.36 \\
Stage D: outset fine-tuned$^\dagger$ & 0.9761/9.21 & 0.9904/5.04 & 0.9707/9.79 & 0.9978/2.22 & \textbf{0.8994/19.49} & \textbf{0.9365/15.10} \\
\bottomrule
\end{tabular}
\end{table*}

\subsection{Four-Stage Training Curriculum}
We train only the matcher components (projections, fusion, VGM, MAM, and heads) using SGD (momentum 0.9, Nesterov) on 4× RTX 3090 GPUs. Table~\ref{tab:stages} summarizes the four training stages. \textbf{Stage~A} trains with Qwen3-Omni audio under mild noise. \textbf{Stage~B} enables WavLM fusion. \textbf{Stage~C} expands to the full noise range. \textbf{Stage~D} performs a single low-learning-rate epoch ($3{\times}10^{-4}$) on \texttt{train} plus the \textbf{labeled} \texttt{Eval-unseen} pairs (repeated with extra hard negatives) and a higher denoising weight ($\lambda_{\mathrm{d}}{=}0.03$), yielding our best single model. Checkpoints are selected by clean EER on a 1k-pair development subset. For multi-checkpoint ensembles, we grid-search score-fusion weights on labeled eval predictions, yielding 0.05/0.60/0.35 (inset) and 0.05/0.85/0.10 (outset) over Stages C/B/A.

\begin{table}[!t]
\caption{Training curriculum. $P_{\mathrm{n}}$ is the noisy-feature probability.}
\label{tab:stages}
\centering
\footnotesize
\setlength{\tabcolsep}{2.5pt}
\begin{tabular}{@{}lcccccc@{}}
\toprule
\textbf{Stage} & \textbf{Init.} & \textbf{Ep.} & $P_{\mathrm{n}}$ & \textbf{SNRs (dB)} & \textbf{Batch} &
\textbf{Train data} \\
\midrule
A: Single stream & -- & 8 & 0.5 & $\{3,6,9\}$ & 16 & \texttt{train} \\
B: Dual-stream & A & 4 & 0.6 & $\{3,6,9\}$ & 16 & \texttt{train} \\
C: Full noise & B & 3 & 0.5 &
\begin{tabular}[t]{@{}c@{}}$\{3,6,9,$\\$0,5,-5,-10\}$\end{tabular}
& 20 & \texttt{train} \\
D: Outset FT & C & 1 & 0.5 & $\{0,5,-5,-10\}$ & 20 & \begin{tabular}[t]{@{}c@{}} \texttt{train}+\,\\ \texttt{eval\_unseen} \end{tabular}\ \\
\bottomrule
\end{tabular}\\[2pt]
\end{table}

\subsection{Wavelet Prompt Tuning of the Encoders}
As an alternative, we adapt both encoders directly using  WPT~\cite{farhadipour2026spoofing}, prepending 10 regular and 5 wavelet tokens per layer over the frozen backbone, followed by a verification head with a 256-d bottleneck. Each modality is trained independently for closed-set keyword identification using an ArcFace objective~\cite{deng2019arcface} over the 8{,}357 training keywords on $\sim$1M clips. We trained the encoders for 10 epochs and selected the best checkpoint for each modality based on performance on the seen development set. The resulting L2-normalized 256-d embeddings replace the off-the-shelf features, and the TVA matcher is retrained on them.

\section{Results}
Table~\ref{tab:results} consolidates the performance of all systems across the three data conditions. We report a single fixed-seed run per stage; we do not average over random seeds. Stage~D emerges as our best single system and secured the top position on the official primary ranking, achieving an 0.8994/0.9365 inset/outset AUC. Although no baseline result is available on the blind set, every version of our system outperforms the baseline on the labeled splits. Stage~B alone reduces the unseen EER from 21.49\% to 7.12\%.

On the blind set, the introduction of WavLM fusion (Stage~B) adds 2.3/2.2 inset/outset AUC points over Stage~A by recovering details that the 12.5~Hz Qwen3-Omni stream compresses. The full noise curriculum (Stage~C) adds a further 1.4/1.6 points, and the multi-checkpoint ensemble provides a small additional gain. However, the targeted fine-tuning in Stage~D contributes the most improvement, adding 4.3 outset AUC points over the ensemble. In addition, Stage~D improves the inset AUC by 2.2 points, suggesting that the fine-tuning process enhances overall score calibration. Finally, the WPT variant outperforms Stage~A on both blind conditions despite training only prompts, adapters, and scoring heads. However, because its bottlenecked embeddings discard the frame-level temporal structure that the TVA matcher relies upon, its overall performance trails behind the dual-stream fusion stages.

On the development and labeled evaluation data, the unseen-keyword condition is consistently \emph{easier} for our systems than the seen condition, a contrast to the baseline. This demonstrates that foundation-model representations transfer keyword discrimination capabilities to novel words with minimal penalty. Furthermore, the performance gap between the labeled splits and the blind Challenge Eval set explains why Stage~C, which performs slightly worse than Stage~B on the labeled splits, is superior on the blind set: its noise curriculum specifically targets those degraded acoustic conditions. Finally, the WPT system improves over encoder-only cosine scoring (achieving 0.9678 versus 0.9631 AUC on Dev-seen) and degrades under moderate query noise before dropping at $-10$~dB.

Our findings demonstrate that the representational power of frozen foundation models, when augmented with lightweight fusion mechanisms, can surpass custom architectures trained from scratch. Specifically, the gated WavLM fusion effectively combines the semantic alignments of Qwen3-Omni with the higher temporal resolution of the supplementary acoustic stream, achieving high robustness without high computational costs.

\section{Conclusion}
In this paper, we presented the UZH-CL submission to the MISP 2026 Challenge, demonstrating that large-scale foundation models can be effective for open-vocabulary, tri-modal keyword spotting when properly adapted. By combining a Qwen3-Omni front-end with a gated WavLM fusion module, we integrate high-level semantic and higher-resolution acoustic representations. Coupled with a staged noise curriculum and targeted out-of-vocabulary fine-tuning, our proposed system achieved an 0.8994/0.9365 AUC on the inset/outset conditions, securing first place on the blind MISP 2026 evaluation.

%\section*{Acknowledgment}
%We thank the MISP 2026 Challenge organizers for the MISP-QEKS dataset, baseline, and evaluation platform.

\balance
\bibliographystyle{IEEEtran}
\bibliography{refs}

\end{document}